\pdfoutput=1
\documentclass[aps,prd,a4paper,preprint,preprintnumbers,titlepage,
nofootinbib,superscriptaddress]{revtex4-2}

\usepackage[a4paper, hdivide={1.91cm,,1.165cm},
vdivide={1.83cm,,3.0cm}]{geometry}

\usepackage{graphicx}
\graphicspath{{figures/}}

\usepackage[hyperfootnotes=false,colorlinks=true,citecolor=blue,urlcolor=blue]{hyperref}

\usepackage{amsfonts}
\usepackage{amsmath}
\usepackage{amssymb}
\usepackage{bbm}
\usepackage{adjustbox}
\usepackage{booktabs}
\usepackage{colortbl}
\usepackage{color}
\usepackage{xcolor}
\usepackage{xspace}
\usepackage{slashed}
\usepackage{cleveref}
\usepackage{tabularx}
\usepackage{multirow}
\usepackage{setspace}
\usepackage{orcidlink}
\usepackage{caption}
\usepackage{subcaption}
\usepackage{enumitem}
\usepackage{tcolorbox}

\allowdisplaybreaks[1]
\newcommand{\GeV}{\mathrm{GeV}}
\newcommand{\MeV}{\mathrm{MeV}}
\newcommand{\qbarq}{\langle \bar{q} q \rangle}
\newcommand{\BQQ}{\mathcal B_{QQ'}}
\newcommand{\BQ}{\mathcal B_Q}
\newcommand{\NMC}{2000}

\newcommand{\rangeATrip}{9$--$30}
\newcommand{\rangeAHTrip}{5$--$11}

\newcommand{\rangeASext}{15$--$84}
\newcommand{\rangeAHSext}{7$--$17}

\newcommand{\SUthreeRangeA}{0.99$--$1.22}
\newcommand{\SUthreeRangeAH}{0.95$--$1.12}
\newcommand{\SUthreeRangeB}{0.93$--$1.19}

\begin{document}

\title{Strong couplings of doubly heavy baryons to singly heavy baryons and heavy mesons from light-cone sum rules}

\author{T.~M.~Aliev\,\orcidlink{0000-0001-8400-7370}}
\email{taliev@metu.edu.tr}
\affiliation{Department of Physics, Middle East Technical University,
Ankara, 06800, Turkey}

\author{S.~Bilmis\,\orcidlink{0000-0002-0830-8873}}
\email{sbilmis@metu.edu.tr}
\affiliation{Department of Physics, Middle East Technical University,
Ankara, 06800, Turkey}
\affiliation{TUBITAK ULAKBIM, Ankara, 06510, Turkey}

\author{M.~Savci\,\orcidlink{0000-0002-6221-4595}}
\email{savci@metu.edu.tr}
\affiliation{Department of Physics, Middle East Technical University,
Ankara, 06800, Turkey}

\date{\today}

\begin{abstract}
We calculate the strong coupling constants of the $J^P=\frac12^+$ doubly heavy baryons $\Xi_{QQ'}$ and $\Omega_{QQ'}$
($QQ'=cc,bb,bc$) with the antitriplet and sextet singly heavy baryons and the pseudoscalar $D_{(s)}$ and $B_{(s)}$ mesons
within light-cone QCD sum rules. Two sum rules are derived for each transition: one with the light-cone distribution amplitudes
of the singly heavy baryon and one with those of the heavy meson. In both cases the contributions of the negative-parity
partners of the baryons are removed. The two sum rules give the same signs for all transitions and, with the same residues of
the singly heavy baryons, magnitudes that agree within a factor of about two, except for the antitriplet transitions
$\mathcal B_{bc}\to\mathcal B_c\bar B_{(s)}$, for which the sum rule with the meson distribution amplitudes is unstable. Our main
results are obtained with the baryon distribution amplitudes. Their magnitudes are $\rangeATrip$ for the antitriplet and
$\rangeASext$ for the sextet baryons with the residues from our two-point sum rules, and $\rangeAHTrip$ and $\rangeAHSext$
with those from sum rules in heavy-quark effective theory. The SU(3) breaking in the couplings is moderate.
\end{abstract}

\keywords{doubly heavy baryons; strong coupling constants; light-cone QCD sum rules; distribution amplitudes}
\maketitle

\section{Introduction}
\label{sec:intro}

Baryons containing two heavy quarks provide a laboratory for heavy-quark symmetry and for the dynamics of a light
quark bound to a heavy diquark. A signal of the doubly charmed baryon $\Xi_{cc}^+$ was reported by the SELEX Collaboration~\cite{SELEX:2002wqn},
but it was not confirmed by other experiments. The
$\Xi_{cc}^{++}$ was observed by the LHCb Collaboration~\cite{LHCb:2017iph}, and its lifetime and several weak decay modes have
since been measured~\cite{LHCb:2018zpl,LHCb:2018pcs,LHCb:2022rpd,LHCb:2025shu}. Recently, the LHCb Collaboration observed the
$\Xi_{cc}^+$~\cite{LHCb:2026pxn}, with a mass about $100~\MeV$ above the SELEX value, and the $\Omega_{cc}^+$~\cite{LHCb:2026lnj}, while the bottom--charm baryons are still
being searched for~\cite{LHCb:2020iko,LHCb:2021xba,LHCb:2022fbu}. The spectra of doubly heavy baryons have been studied
extensively, for example, in QCD sum
rules~\cite{Kiselev:2001fw,Zhang:2008rt,Wang:2010hs,Aliev:2012ru,Aliev:2019lvd} and lattice QCD~\cite{Brown:2014ena}.

Weak decays of doubly heavy baryons into two hadrons are dominated by long-distance contributions, which are commonly
estimated with the final-state rescattering mechanism~\cite{Yu:2017zst,Han:2021azw,Wang:2022wrb,Hu:2024uia,Hu:2026drh}
or with pole models~\cite{Sharma:2017txj,Dhir:2018twm}. When a doubly heavy baryon appears as an intermediate state,
for instance in the decays $\Lambda_b\to\Xi_{cc}^+D^-$~\cite{Geng:2025gtd} and $\Xi_{bc}^+\to\Xi_c^+J/\psi$~\cite{Hu:2025pjg}, or
as a pole in the $u$ channel~\cite{Sharma:2017txj,Dhir:2018twm}, these analyses require the strong couplings of doubly heavy
baryons to a singly heavy baryon and a heavy meson, $\BQQ\to\BQ M$. These couplings are also the basic input of
one-meson-exchange descriptions of heavy--heavy hadronic systems.

The couplings $g_{\BQQ\BQ M}$ have so far been estimated with flavor symmetry~\cite{Verma:1995bx,Sharma:2017txj,Dhir:2018twm},
and calculated with light-cone sum rules (LCSR) using the distribution amplitudes of the
antitriplet~\cite{Hu:2025ajx} and sextet~\cite{Xiaohui:2026owo} heavy baryons, in the latter case only for the doubly charmed
baryons. To our knowledge, the couplings of the $bb$ and $bc$ baryons to the sextet baryons have not
been calculated before. The strong couplings of doubly heavy baryons with light mesons have been studied in
QCD sum rules~\cite{Olamaei:2020bvw,Alrebdi:2020rev,Rostami:2020euc,Aliev:2020aon,Aliev:2020lly}, and those of singly heavy
baryons with nucleons and heavy mesons in Refs.~\cite{Navarra:1998vi,Khodjamirian:2011jp,Azizi:2014bua,Azizi:2015tya}.

In the present work, we calculate the couplings $g_{\BQQ\BQ M}$ for all ground-state doubly heavy baryons with $QQ'=cc$,
$bb$, and $bc$, the antitriplet and sextet singly heavy baryons, and the pseudoscalar $D_{(s)}$ and $B_{(s)}$ mesons. We use
the LCSR method~\cite{Balitsky:1989ry,Chernyak:1990ag,Braun:1997kw} in two different forms. In the first one, the singly
heavy baryon is the on-shell state, and the transition is expressed in terms of its light-cone distribution amplitudes
(LCDAs) in heavy-quark effective theory (HQET)~\cite{Ball:2008fw,Ali:2012pn,Bell:2013tfa}. In the second one, the heavy meson is
on shell, and the LCDAs of the $B$ meson~\cite{Grozin:1996pq,Kawamura:2001jm,Braun:2003wx,Khodjamirian:2006st} are used. The LCDAs of
the $B$ meson have recently been combined with the interpolating current of a baryon in the calculation of the $B\to p$ form
factors~\cite{Biswas:2026oxq}.
The two sum rules use different distribution amplitudes and different duality approximations, so their comparison
provides a test of the method. In both cases, we remove the contributions of the negative-parity partners of the
baryons~\cite{Jido:1996ia,Khodjamirian:2011jp,Aliev:2016bhd,Aliev:2017tej}, which lie close to the ground states and
cannot be absorbed into the continuum.

The paper is organized as follows. In Sec.~\ref{sec:framework}, we introduce the interpolating currents and derive the
two sum rules. In Sec.~\ref{sec:numerics}, we present the numerical analysis and compare our results with previous
analyses. Our conclusions are summarized in Sec.~\ref{sec:conclusion}. The two-point sum rules for the residues, the
projectors of the heavy-baryon LCDAs, and the operator product expansion (OPE) of the second sum rule are collected in
the Appendices.

\section{Theoretical framework}
\label{sec:framework}

We consider the transitions
\begin{equation}
\BQQ(p+q)\to\BQ(p)\,M(q),
\label{eq:proc}
\end{equation}
where $\BQQ$ denotes $\Xi_{QQ'}$ or $\Omega_{QQ'}$, $\BQ$ an antitriplet ($\Lambda_Q$, $\Xi_Q$) or sextet ($\Sigma_Q$,
$\Xi'_Q$, $\Omega_Q$) baryon containing the quark $Q$, and $M$ the pseudoscalar meson containing $Q'$. For $QQ'=bc$ both
assignments, $\BQ=\mathcal B_b$ with $M=D_{(s)}$ and $\BQ=\mathcal B_c$ with $M=\bar B_{(s)}$, are considered. The
coupling constant $g$ is defined by
\begin{equation}
\langle\BQ(p)M(q)|\BQQ(p+q)\rangle=g\,\bar u(p)\,i\gamma_5\,u(p+q) .
\label{eq:gdef}
\end{equation}

For all baryons we employ the Ioffe-type currents~\cite{Ioffe:1981kw} with mixing parameter $\beta=-1$. The doubly heavy
baryons with light quark $q$ are interpolated by
\begin{equation}
\eta_{QQ'}=\frac1{\sqrt2}\,\epsilon^{abc}\Big[(Q^{aT}Cq^b)\gamma_5Q'^c+(Q'^{aT}Cq^b)\gamma_5Q^c
+\beta(Q^{aT}C\gamma_5q^b)Q'^c+\beta(Q'^{aT}C\gamma_5q^b)Q^c\Big],
\label{eq:curDH}
\end{equation}
which for $Q=Q'$ reduces to $\eta_{QQ}=\sqrt2\,\epsilon^{abc}[(Q^{aT}Cq^b)\gamma_5Q^c+\beta(Q^{aT}C\gamma_5q^b)Q^c]$. For
$\beta=-1$ the current $\eta_{QQ}$ equals $-1/\sqrt2$ times the current $\epsilon^{abc}(Q^{aT}C\gamma_\mu Q^b)\gamma^\mu\gamma_5q^c$
used in Ref.~\cite{Hu:2025ajx}. The current~\eqref{eq:curDH} is symmetric in $Q$ and $Q'$. For $QQ'=bc$ we therefore consider the
states $\Xi_{bc}$ and $\Omega_{bc}$, and not $\Xi'_{bc}$ and $\Omega'_{bc}$, which are interpolated by currents antisymmetric in $Q$
and $Q'$. The antitriplet and sextet singly heavy baryons with light quarks $q_1q_2$ are interpolated by
\begin{align}
\eta_{\Lambda}&=\frac1{\sqrt6}\,\epsilon^{abc}\Big[2(q_1^{aT}Cq_2^b)\gamma_5Q^c+(q_1^{aT}CQ^b)\gamma_5q_2^c-(q_2^{aT}CQ^b)\gamma_5q_1^c
\nonumber\\&\qquad
+\beta\big\{2(q_1^{aT}C\gamma_5q_2^b)Q^c+(q_1^{aT}C\gamma_5Q^b)q_2^c-(q_2^{aT}C\gamma_5Q^b)q_1^c\big\}\Big],
\label{eq:curL}\\
\eta_{\Sigma}&=-\frac1{\sqrt2}\,\epsilon^{abc}\Big[(q_1^{aT}CQ^b)\gamma_5q_2^c+(q_2^{aT}CQ^b)\gamma_5q_1^c
+\beta\big\{(q_1^{aT}C\gamma_5Q^b)q_2^c+(q_2^{aT}C\gamma_5Q^b)q_1^c\big\}\Big],
\label{eq:curS}
\end{align}
with $(q_1,q_2)=(u,d)$ for $\Lambda_Q$ and $\Sigma_Q^{(0,+)}$, $(u\,{\rm or}\,d,s)$ for $\Xi_Q$ and $\Xi'_Q$. For two identical light
quarks ($\Sigma_c^{++}$, $\Sigma_c^0$, $\Sigma_b^+$, $\Sigma_b^-$, $\Omega_Q$) we use $\eta_\Sigma=-\epsilon^{abc}[(q^{aT}CQ^b)\gamma_5q^c+\beta(q^{aT}C\gamma_5Q^b)q^c]$, so that the residues of the members of an isospin multiplet coincide.

The residues of the positive- and negative-parity baryons and the decay constants of the mesons are defined by
\begin{equation}
\langle0|\eta|\mathcal B(p)\rangle=\lambda_+u(p),\qquad
\langle0|\eta|\mathcal B^-(p)\rangle=\lambda_-\gamma_5u(p),\qquad
\langle0|\bar q\,i\gamma_5Q'|M(q)\rangle=\frac{f_Mm_M^2}{m_{Q'}+m_q}.
\label{eq:residues}
\end{equation}
The residues $\lambda_+$ of the doubly heavy and singly heavy baryons are denoted by $\lambda_{\BQQ}$ and $\lambda_{\BQ}$, respectively.
They have been calculated
in QCD sum rules before~\cite{Wang:2009cr,Wang:2010hs,Wang:2010fq,Aliev:2012ru,Hu:2017dzi}, but with different currents, quark
masses, or treatment of the negative-parity states. For consistency, we determine them from two-point sum rules with the same
currents and inputs as for the couplings (Appendix~\ref{app:2pt}).

As already noted in Sec.~\ref{sec:intro}, we determine the coupling constant $g$ in Eq.~\eqref{eq:gdef} with two different methods,
which are based on the LCDAs of the singly heavy baryon and of the heavy meson, respectively.

In the first method (``method (a)''), we start from the correlation function
\begin{equation}
\Pi^{(a)}(p,q)=i\int d^4x\,e^{-iq\cdot x}\,\langle0|T\big\{\eta_{QQ'}(0)\,\bar J_M(x)\big\}|\BQ(p)\rangle
=\big[\Pi_1(s_1,s_2)+\Pi_2(s_1,s_2)\,\slashed q\big]\gamma_5u(p),
\label{eq:corrA}
\end{equation}
where $\bar J_M=\bar Q'\,i\gamma_5q_2$, $s_1=(p+q)^2$, and $s_2=q^2$. Inserting the doubly heavy baryons of
both parities and the pseudoscalar meson, we obtain the hadronic representation
\begin{equation}
\Pi^{(a)}=\frac{if_Mm_M^2}{(m_{Q'}+m_q)(m_M^2-s_2)}
\Big[\frac{\lambda_+g_+}{m_+^2-s_1}\big\{(m_+-m_{\BQ})+\slashed q\big\}
+\frac{\lambda_-\tilde g_-}{m_-^2-s_1}\big\{(m_-+m_{\BQ})-\slashed q\big\}\Big]\gamma_5u(p)+\cdots ,
\label{eq:hadA}
\end{equation}
where $m_\pm$ are the masses of the $\frac12^\pm$ doubly heavy baryons, $\lambda_+\equiv\lambda_{\BQQ}$, $g_+\equiv g$, $\tilde g_-$ is proportional to the
coupling of the $\frac12^-$ state, and the ellipsis denotes the contributions of higher states. The two structures depend
on the two unknown products $\lambda_+g_+$ and $\lambda_-\tilde g_-$, and the combination
\begin{equation}
\Pi_1+(m_-+m_{\BQ})\,\Pi_2
\label{eq:removeA}
\end{equation}
contains only the positive-parity state. The structure $\slashed q\gamma_5$ alone, which was used in Refs.~\cite{Hu:2025ajx,Xiaohui:2026owo},
includes the $\frac12^-$ contribution with opposite sign.

In the OPE, the correlation function is expressed in terms of the LCDAs of the singly heavy
baryon in HQET~\cite{Ball:2008fw,Ali:2012pn}. For the antitriplet,
\begin{equation}
\epsilon^{ijk}\langle0|\big(q_1^{iT}(t_1n)\,C\gamma_5\Gamma\,q_2^j(t_2n)\big)Q^k(0)|\BQ(v)\rangle
=\left\{f^{(1)}\psi_2,\ f^{(2)}\psi_{3\sigma},\ f^{(2)}\psi_{3s},\ f^{(1)}\psi_4\right\}(t_1,t_2)\,u(v)
\label{eq:DA3}
\end{equation}
for $\Gamma=\slashed n,\ \frac i2\sigma_{\bar nn},\ 1,\ \bar{\slashed n}$, respectively, with the light-cone vectors
$n=x/v\cdot x$ and $\bar n=2v-n$, and
$\psi(t_1,t_2)=\int d\omega_1d\omega_2\,e^{-i\omega_1t_1-i\omega_2t_2}\psi(\omega_1,\omega_2)$. The corresponding
definitions for the sextet involve eight functions. In the local limit $t_1=t_2=0$, these matrix elements are related to the residue
$\lambda_{\BQ}$ of Eq.~\eqref{eq:residues}. With $f^{(1)}=f^{(2)}$~\cite{Groote:1997yr,Ali:2012pn}, we obtain
\begin{equation}
f^{(1)}=f^{(2)}=-c_{\BQ}\,\lambda_{\BQ},\qquad
c_{\BQ}=\begin{cases}
\sqrt{2/3} & \text{for the antitriplet baryons},\\
\sqrt2 & \text{for the sextet baryons with } q_1\neq q_2,\\
2 & \text{for the sextet baryons with } q_1=q_2 .
\end{cases}
\label{eq:fnorm}
\end{equation}
The LCDAs are therefore normalized by the residue $\lambda_{\BQ}$. The projectors that follow from the definitions of the LCDAs are
given in Appendix~\ref{app:proj}. In our calculation, the heavy quark $Q'$ is described by the free propagator
\begin{equation}
S_{Q'}(x)=\int\frac{d^4k}{(2\pi)^4}\,e^{-ik\cdot x}\,\frac{i(\slashed k+m_{Q'})}{k^2-m_{Q'}^2},
\label{eq:propQ}
\end{equation}
and the terms proportional to $1/v\cdot x$ are integrated by parts, with $\bar\Psi(\omega)=\int_0^\omega d\tau\,\psi(\tau)$. For the
antitriplet we obtain, at $\beta=-1$,
\begin{align}
\Pi_1^{\rm OPE}&=\frac{iN}{2}\int_0^\infty d\omega_2\,\bigg\{
\frac{f^{(2)}\big[(2m_{Q'}+\omega_2)\psi_{3s}-3\bar\Psi_{3\sigma}\big]-f^{(1)}\big[(m_{Q'}+2v\cdot q+2\omega_2)\psi_2-2\bar\Psi_{4-2}\big]}
{K^2-m_{Q'}^2}
\nonumber\\&\qquad
+\frac{2f^{(2)}(q^2+\omega_2v\cdot q)\bar\Psi_{3\sigma}-f^{(1)}m_{Q'}(2m_{Q'}+\omega_2)\bar\Psi_{4-2}}{(K^2-m_{Q'}^2)^2}\bigg\},
\label{eq:opeA1}\\
\Pi_2^{\rm OPE}&=\frac{iN}{2}\int_0^\infty d\omega_2\,\bigg\{-\frac{f^{(2)}\psi_{3s}}{K^2-m_{Q'}^2}
+\frac{f^{(1)}m_{Q'}\bar\Psi_{4-2}+2f^{(2)}(v\cdot q+\omega_2)\bar\Psi_{3\sigma}}{(K^2-m_{Q'}^2)^2}\bigg\},
\label{eq:opeA}
\end{align}
where $K=q+\omega_2v$, $N=\sqrt2$ ($1/\sqrt2$) for $Q=Q'$ ($Q\neq Q'$), $\psi(\omega_2)=\int d\omega_1\,\psi(\omega_1,\omega_2)$,
and $\bar\Psi_{4-2}$ is the integral of $\psi_4-\psi_2$. The sextet functions have a similar but longer form and are available from the authors upon request.

With $\sigma=\omega_2/m_{\BQ}$, the denominators take the form
\begin{equation}
m_{Q'}^2-K^2=m_{Q'}^2+\sigma\bar\sigma m_{\BQ}^2-\bar\sigma s_2-\sigma s_1,\qquad \bar\sigma=1-\sigma .
\label{eq:denA}
\end{equation}
We apply the double Borel transformation in $s_1$ and $s_2$, with parameters $M_1^2$ and $M_2^2$. For a term with power $n$ of
the denominator,
\begin{equation}
\mathcal B_{M_1^2}\mathcal B_{M_2^2}\int_0^1d\sigma\,\frac{G(\sigma)}{(m_{Q'}^2+\sigma\bar\sigma m_{\BQ}^2-\bar\sigma s_2-\sigma s_1)^n}
=\frac{(M^2)^{2-n}}{\Gamma(n)}\,G(\sigma_0)\,e^{-(m_{Q'}^2+\sigma_0\bar\sigma_0m_{\BQ}^2)/M^2},
\label{eq:borel}
\end{equation}
with
\begin{equation}
\sigma_0=\frac{M_2^2}{M_1^2+M_2^2},\qquad M^2=\frac{M_1^2M_2^2}{M_1^2+M_2^2} .
\label{eq:sigma0}
\end{equation}
Powers of $s_1$ and $s_2$ in the numerators are generated by derivatives with respect to $1/M_1^2$ and $1/M_2^2$. The LCDAs are thus
probed at the single point $\omega_2=\omega_0\equiv\sigma_0m_{\BQ}$, and the natural variables of the sum rule are $\sigma_0$ and $M^2$.

The double spectral density involves the LCDAs at negative light-quark momenta, where the exponential models are not reliable. We
therefore subtract the continuum in the combined variable $S=\sigma_0s_1+\bar\sigma_0s_2$~\cite{Belyaev:1994zk,Khodjamirian:2011jp},
for which $s_1/M_1^2+s_2/M_2^2=S/M^2$, and keep only the region $S<S_0\equiv\sigma_0s_0^{(1)}+\bar\sigma_0s_0^{(2)}$. Here,
$s_0^{(1)}$ and $s_0^{(2)}$ are the continuum thresholds in the doubly heavy baryon and meson channels. After the Borel
transformation, every OPE term has the form $C_k(\sigma_0)\,(M^2)^ke^{-A/M^2}$ with integer $k$ and
$A=m_{Q'}^2+\sigma_0\bar\sigma_0m_{\BQ}^2$, and the subtraction amounts to
\begin{equation}
(M^2)^ke^{-A/M^2}\to(M^2)^k\Big[e^{-A/M^2}-e^{-S_0/M^2}\sum_{j=0}^{k-1}\frac1{j!}\Big(\frac{S_0-A}{M^2}\Big)^j\Big],\qquad k\ge1,
\label{eq:cont}
\end{equation}
while the terms with $k\le0$ are not modified. Equation~\eqref{eq:cont} includes the surface terms~\cite{Khodjamirian:2011jp}.

Matching Eq.~\eqref{eq:hadA} with the OPE after the Borel transformation, we obtain the sum rule
\begin{equation}
g=\frac{m_{Q'}+m_q}{i\lambda_{\BQQ}f_Mm_M^2}\,e^{m_+^2/M_1^2+m_M^2/M_2^2}\,
\frac{\widehat\Pi_1+(m_-+m_{\BQ})\,\widehat\Pi_2}{m_++m_-},
\label{eq:srA}
\end{equation}
where $\widehat\Pi_i$ denote the Borel-transformed and continuum-subtracted invariant functions.

In the second method (``method (b)''), we consider the correlation function
\begin{equation}
\Pi^{(b)}(p,q)=i\int d^4x\,e^{i(p+q)\cdot x}\,\langle0|T\big\{\eta_{QQ'}(x)\,\bar\eta_{\BQ}(0)\big\}|M(q)\rangle
=\big[\Pi_1+\Pi_2\slashed p+\Pi_3\slashed q+\Pi_4\slashed q\slashed p\big]\gamma_5 ,
\label{eq:corrB}
\end{equation}
with $s_1=(p+q)^2$ and $s_2=p^2$. Both baryons are now off shell, and the hadronic representation contains the four
combinations of the positive- and negative-parity states,
\begin{equation}
\Pi^{(b)}=\sum_{a,b=\pm}\frac{X_{ab}\,\Gamma_{ab}(p,q)}{(m_{1a}^2-s_1)(m_{2b}^2-s_2)}+\cdots ,\qquad X_{++}=\lambda_{\BQQ}\lambda_{\BQ}\,g,
\label{eq:hadB}
\end{equation}
where $m_{1\pm}$ and $m_{2\pm}$ are the masses of the $\frac12^\pm$ doubly heavy and singly heavy baryons, and
$\Gamma_{ab}$ follow from the matrix elements~\eqref{eq:residues} and the vertices $i\gamma_5$ (equal parities) and $1$
(opposite parities). Solving the resulting system of four equations for $X_{++}$, we obtain
\begin{equation}
X_{++}=\frac{(\Pi_1-m_{2-}\Pi_2)+(m_{1-}+m_{2+})(\Pi_3-m_{2-}\Pi_4)}{(m_{1+}+m_{1-})(m_{2+}+m_{2-})} .
\label{eq:removeB}
\end{equation}

In the OPE, the heavy quark $Q'$ and the light antiquark of the meson are described by the two-particle LCDAs
of the heavy meson~\cite{Grozin:1996pq,Khodjamirian:2006st}. The matrix element required is
\begin{equation}
\langle0|Q'_{\beta}(x)\,\bar q_{\alpha}(0)|M(q)\rangle=\frac{if_Mm_M}{4}\int_0^\infty d\omega\,e^{-i(q-\omega v)\cdot x}
\Big[(1+\slashed v)\Big\{\phi_+(\omega)-\frac{\phi_+(\omega)-\phi_-(\omega)}{2v\cdot x}\,\slashed x\Big\}\gamma_5\Big]_{\beta\alpha},
\label{eq:DAB}
\end{equation}
with $v=q/m_M$. Equation~\eqref{eq:DAB} follows from the standard
definition~\cite{Grozin:1996pq,Khodjamirian:2006st} by a translation. In the meson, the light antiquark carries the momentum
$\omega v$ and the heavy quark $Q'$ the remaining momentum $q-\omega v$. For the heavy quark $Q$, we use the propagator~\eqref{eq:propQ} with $m_{Q'}\to m_Q$, and for the light quark the free massless
propagator
\begin{equation}
S_q(x)=\int\frac{d^4k}{(2\pi)^4}\,e^{-ik\cdot x}\,\frac{i\slashed k}{k^2}=\frac{i\slashed x}{2\pi^2x^4} .
\label{eq:propq}
\end{equation}
The contributions of four-particle operators are neglected. The resulting
invariant functions are given in Appendix~\ref{app:opeB} as integrals over the LCDAs and the variable $s$ of the dispersion
representation. The Borel transformation and the continuum subtraction proceed as in method (a), with $m_{Q'}^2\to s$ and
$m_{\BQ}\to m_M$ in Eqs.~\eqref{eq:borel} and \eqref{eq:cont}, and the LCDAs are probed at $\omega_0=\sigma_0m_M$. The sum rule reads
\begin{equation}
g=\frac{e^{m_{1+}^2/M_1^2+m_{2+}^2/M_2^2}}{\lambda_{\BQQ}\lambda_{\BQ}}\,\widehat X_{++},
\label{eq:srB}
\end{equation}
where $\widehat X_{++}$ is Eq.~\eqref{eq:removeB} with the Borel-transformed invariant functions. The residue $\lambda_{\BQ}$ is the same
quantity that normalizes the LCDAs in method (a), Eq.~\eqref{eq:fnorm}. The coupling is therefore proportional to $\lambda_{\BQ}$ in
method (a) and inversely proportional to it in method (b).

The OPE is calculated with the FeynCalc package~\cite{Mertig:1990an,Shtabovenko:2016sxi,Shtabovenko:2020gxv,Shtabovenko:2023idz}.

\section{Numerical analysis}
\label{sec:numerics}

The input parameters are collected in Table~\ref{tab:inputs}. We use $\overline{\rm MS}$ heavy-quark masses in both the
two-point and the light-cone sum rules. The masses of the doubly heavy baryons are taken from experiment for the
$cc$ states and from lattice QCD~\cite{Brown:2014ena} for the $bc$ and $bb$ states. For the negative-parity partners we use
the experimental masses of $\Lambda_b(5912)$, $\Lambda_c(2595)$, and $\Xi_c(2790)$, the QCD sum-rule values of
Refs.~\cite{Aliev:2019lvd,Aliev:2017led} for the $\Omega_c$ and the doubly heavy baryons, and $m_-=m_++(0.35\pm0.15)~\GeV$
otherwise.

\begin{table}[!htbp]
\caption{Input parameters. The quark masses are the $\overline{\rm MS}$ masses $m_c(m_c)$, $m_b(m_b)$, and $m_s(2~\GeV)$. The residues
are given in Table~\ref{tab:residues}.}
\label{tab:inputs}
\begin{ruledtabular}
\begin{tabular}{ll}
Parameter & Value \\
\hline
$m_c$, $m_b$ & $1.273\pm0.005$, $4.183\pm0.007~\GeV$~\cite{ParticleDataGroup:2024cfk} \\
$m_s$ & $93.5\pm0.8~\MeV$~\cite{ParticleDataGroup:2024cfk} \\
$\qbarq$, $\langle\bar ss\rangle/\qbarq$, $m_0^2$ & $-(0.24\pm0.01)^3~\GeV^3$, $0.8\pm0.1$, $0.8\pm0.2~\GeV^2$ \\
$f_D$, $f_{D_s}$ & $212.0\pm0.7$, $249.9\pm0.5~\MeV$~\cite{FlavourLatticeAveragingGroupFLAG:2024oxs} \\
$f_B$, $f_{B_s}$ & $190.0\pm1.3$, $230.3\pm1.3~\MeV$~\cite{FlavourLatticeAveragingGroupFLAG:2024oxs} \\
$m_{\Xi_{cc}}$, $m_{\Omega_{cc}}$ & $3621.6\pm0.4$~\cite{ParticleDataGroup:2024cfk}, $3725.9\pm1.3~\MeV$~\cite{LHCb:2026lnj} \\
$m_{\Xi_{bc}}$, $m_{\Omega_{bc}}$ & $6943\pm43$, $6998\pm34~\MeV$~\cite{Brown:2014ena} \\
$m_{\Xi_{bb}}$, $m_{\Omega_{bb}}$ & $10143\pm38$, $10273\pm34~\MeV$~\cite{Brown:2014ena} \\
$m_-$ of $\Xi_{cc}$, $\Omega_{cc}$ & $4.03\pm0.20$, $4.16\pm0.14~\GeV$~\cite{Aliev:2019lvd} \\
$m_-$ of $\Xi_{bc}$, $\Omega_{bc}$ & $7.14\pm0.11$, $7.20\pm0.11~\GeV$~\cite{Aliev:2019lvd} \\
$m_-$ of $\Xi_{bb}$, $\Omega_{bb}$ & $10.32\pm0.10$, $10.37\pm0.10~\GeV$~\cite{Aliev:2019lvd} \\
$m_-$ of $\Omega_c$ & $3.00\pm0.01~\GeV$~\cite{Aliev:2017led} \\
$\lambda_B$, $\lambda_{B_s}/\lambda_B$ & $0.40\pm0.10~\GeV$~\cite{Braun:2003wx,Beneke:2018wjp}, $1.19\pm0.14$~\cite{Khodjamirian:2020hob} \\
$\lambda_D$ & $\lambda_B\pm0.15~\GeV$ \\
\end{tabular}
\end{ruledtabular}
\end{table}

For the heavy-baryon LCDAs we use the exponential models of Ref.~\cite{Ali:2012pn},
\begin{equation}
\begin{aligned}
\psi_2(\omega,u)&=\omega^2u\bar u\sum_n\frac{a_n}{\varepsilon_n^4}\frac{C_n^{3/2}(2u-1)}{|C_n^{3/2}|^2}e^{-\omega/\varepsilon_n},\qquad
\psi_3(\omega,u)=\frac\omega2\sum_n\frac{a_n}{\varepsilon_n^3}\frac{C_n^{1/2}(2u-1)}{|C_n^{1/2}|^2}e^{-\omega/\varepsilon_n},\\
\psi_4(\omega,u)&=\sum_n\frac{a_n}{\varepsilon_n^2}\frac{C_n^{1/2}(2u-1)}{|C_n^{1/2}|^2}e^{-\omega/\varepsilon_n},
\end{aligned}
\label{eq:models}
\end{equation}
where $|C_n^\nu|^2=\int_0^1du\,[C_n^\nu(2u-1)]^2$, $\omega_1=u\omega$, and $\omega_2=\bar u\omega$. The parameters $a_n$ and
$\varepsilon_n$ are given in Ref.~\cite{Ali:2012pn} as functions of a parameter $A$. We take $A=\frac12$ as the central value and, as
alternative models, $A=0.24$, used in Ref.~\cite{Hu:2025ajx}, and, for the antitriplet, the models of Ref.~\cite{Ball:2008fw}. For
$A<0.64$, one component of $\psi_{3s}$ is not integrable and is omitted. For the meson LCDAs we use the exponential model,
$\phi_+(\omega)=\omega\,e^{-\omega/\lambda_M}/\lambda_M^2$ and $\phi_-(\omega)=e^{-\omega/\lambda_M}/\lambda_M$, with
$\lambda_M=\lambda_{B}$, $\lambda_{B_s}$, or $\lambda_{D_{(s)}}$. These parameters, defined by the inverse moment
$\lambda_M^{-1}=\int_0^\infty d\omega\,\phi_+(\omega)/\omega$, are not to be confused with the residues. Three-particle LCDAs are not included.

The residues of the baryons are determined from the two-point sum rules of Appendix~\ref{app:2pt}. For the singly heavy baryons, they
can also be obtained from HQET sum rules~\cite{Groote:1997yr,Ball:2008fw,Ali:2012pn}. Both sets are given in Table~\ref{tab:residues}.
The HQET sum rules give $\lambda_{\Lambda_b}=0.026\pm0.004$ and $\lambda_{\Sigma_b}=0.019\pm0.003~\GeV^3$, which are smaller than our
values, $0.064\pm0.004$ and $0.086\pm0.004~\GeV^3$, by factors of about $2.5$ and $4.5$, while for the charmed baryons the two
determinations agree within a factor of about $1.8$.

We therefore give the results of method (a) for both sets, referred to as two-point and HQET residues. The results of method (b) are
obtained with the two-point residues. When the two-point residues are used in method (a), we include an uncertainty of $10\%$ for the
relation $f^{(1)}=f^{(2)}$ in Eq.~\eqref{eq:fnorm}.

In both methods, $\sigma_0$ is chosen such that $\omega_0=0.3$--$0.6~\GeV$, where the LCDAs are sizable. At smaller $\omega_0$, the
antitriplet couplings decrease rapidly and, for most transitions, change sign at $\omega_0\approx0.15$--$0.26~\GeV$, while at larger
$\omega_0$ only the model-dependent tails of the LCDAs contribute. In method (a) the Borel parameter of
the meson channel is varied in $M_2^2=1.5$--$3~\GeV^2$ for $D_{(s)}$ and $5$--$10~\GeV^2$ for $B_{(s)}$ mesons, which gives
$M^2=(1-\sigma_0)M_2^2$. In method (b), $M_2^2$ is taken from the Borel window of the two-point sum rule of the singly heavy
baryon. The thresholds are chosen near the expected first radial excitations: $\sqrt{s_0^{(1)}}=m_++0.6~\GeV$ for the doubly heavy
baryons and $\sqrt{s_0^{(2)}}=m_M+0.5$ ($D$) and $m_M+0.6~\GeV$ ($B$) in method (a), and the two-point thresholds of both baryons in
method (b), each varied by $\pm0.1~\GeV$. The working regions are chosen such that the pole contribution of the combinations
\eqref{eq:removeA} and \eqref{eq:removeB} exceeds $50\%$. At the center of the working regions, the couplings change by at most about $5\%$ when the thresholds are varied.

\begin{figure}[!htbp]
\centering
\includegraphics[width=\linewidth]{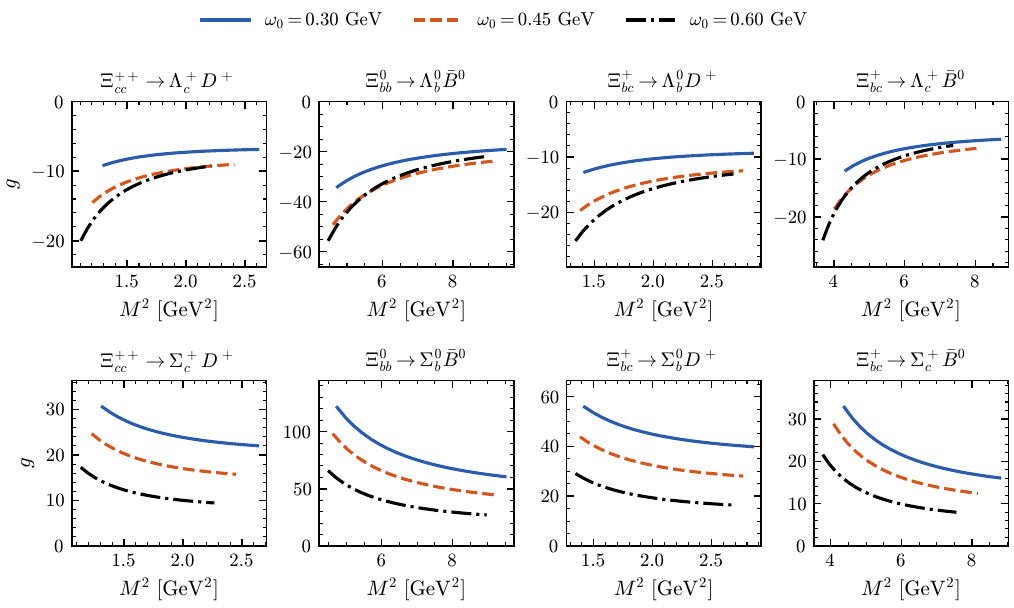}
\caption{Dependence of the couplings $g$ (negative-parity states removed) from method (a) on the Borel parameter $M^2$, for
three values of the point $\omega_0=\sigma_0m_{\BQ}$ at which the LCDAs are probed. The upper panels show antitriplet and the
lower panels sextet transitions. The model of Ref.~\cite{Ali:2012pn} with $A=\frac12$, the residues of the singly heavy baryons from our
two-point sum rules, and central values of the other inputs are used.}
\label{fig:borelA}
\end{figure}

Figure~\ref{fig:borelA} shows the dependence of the couplings of method (a) on $M^2$ for three values of $\omega_0$.
At $\omega_0=0.45~\GeV$, the couplings change over the working regions of $M^2$ by factors of $1.6$--$2.3$ in method (a) and by
factors of up to $2.2$ in method (b). When $\omega_0$ is varied between $0.3$ and $0.6~\GeV$, the antitriplet couplings of method (a)
change by factors of $1.3$--$1.6$, and the sextet couplings decrease by about a factor of two. In method (b), the couplings increase
by factors of $3$--$4$ for the antitriplet and $2$--$3$ for the sextet baryons, except for the antitriplet transitions
$\mathcal B_{bc}\to\mathcal B_c\bar B_{(s)}$, where the factor is about eight. These dependences dominate the uncertainties
quoted below.

The uncertainties are obtained in a Monte Carlo analysis with $\NMC$ samples, in which the inputs, the residues, $\omega_0$, $M^2$, the
thresholds, and, in method (a), the LCDA models are varied simultaneously within their ranges. We quote the medians and the central
$68\%$ intervals, which refer to the leading-order sum rules with $\overline{\rm MS}$ quark masses. The results are given in Table~\ref{tab:results}.

\begin{table*}[!htbp]
\caption{Strong couplings $g$ from methods (a) and (b). The values are the medians and the central $68\%$ intervals of the Monte Carlo
analysis, with $\lambda_+>0$ for all baryons. $^{\dagger}$Parity decomposition unstable, see text.}
\label{tab:results}
\begin{ruledtabular}
{\small
\begin{tabular}{lccc}
 & \multicolumn{2}{c}{Method (a)} & Method (b) \\
Transition & two-point residues & HQET residues & two-point residues \\
\hline
\multicolumn{4}{l}{$\mathcal B_{cc}\to\mathcal B_c\,D_{(s)}$} \\
$\Xi_{cc}^{++}\to\Lambda_c^+D^+$ & $-9.1^{+1.7}_{-2.6}$ & $-9.2^{+3.3}_{-3.9}$ & $-6.6^{+2.7}_{-2.1}$$^{\dagger}$ \\
$\Xi_{cc}^{++}\to\Xi_c^+D_s^+$ & $-10.1^{+2.1}_{-2.7}$ & $-9.1^{+3.2}_{-4.0}$ & $-6.6^{+3.1}_{-3.5}$$^{\dagger}$ \\
$\Omega_{cc}^{+}\to\Xi_c^+D^0$ & $10.8^{+2.6}_{-1.8}$ & $10.0^{+4.0}_{-3.3}$ & $7.0^{+2.7}_{-2.9}$$^{\dagger}$ \\
$\Xi_{cc}^{++}\to\Sigma_c^+D^+$ & $17.3^{+5.1}_{-4.9}$ & $9.9^{+4.2}_{-3.3}$ & $36.5^{+7.1}_{-9.0}$ \\
$\Xi_{cc}^{++}\to\Xi_c^{\prime+}D_s^+$ & $18.7^{+5.2}_{-4.7}$ & $10.5^{+4.9}_{-3.7}$ & $41.7^{+10.6}_{-12.0}$ \\
$\Omega_{cc}^{+}\to\Xi_c^{\prime+}D^0$ & $18.6^{+5.6}_{-5.3}$ & $10.4^{+4.8}_{-3.9}$ & $37.6^{+9.4}_{-9.2}$ \\
$\Omega_{cc}^{+}\to\Omega_c^0D_s^+$ & $29.5^{+8.4}_{-6.7}$ & $15.5^{+7.9}_{-5.8}$ & $58.7^{+18.4}_{-16.5}$ \\
\hline
\multicolumn{4}{l}{$\mathcal B_{bb}\to\mathcal B_b\,\bar B_{(s)}$} \\
$\Xi_{bb}^{0}\to\Lambda_b^0\bar B^0$ & $-26.1^{+5.8}_{-10.3}$ & $-10.6^{+2.7}_{-4.2}$ & $-14.2^{+6.0}_{-8.2}$$^{\dagger}$ \\
$\Xi_{bb}^{0}\to\Xi_b^0\bar B_s^0$ & $-28.0^{+7.5}_{-11.7}$ & $-10.4^{+2.9}_{-4.7}$ & $-15.0^{+7.7}_{-11.3}$$^{\dagger}$ \\
$\Omega_{bb}^{-}\to\Xi_b^0B^-$ & $30.2^{+15.6}_{-8.8}$ & $11.3^{+6.3}_{-3.4}$ & $14.4^{+11.6}_{-7.0}$$^{\dagger}$ \\
$\Xi_{bb}^{0}\to\Sigma_b^0\bar B^0$ & $53.9^{+23.6}_{-16.9}$ & $11.9^{+5.3}_{-3.8}$ & $75.0^{+24.2}_{-18.8}$ \\
$\Xi_{bb}^{0}\to\Xi_b^{\prime0}\bar B_s^0$ & $56.1^{+25.3}_{-16.3}$ & $12.0^{+5.7}_{-3.6}$ & $83.6^{+36.0}_{-25.8}$ \\
$\Omega_{bb}^{-}\to\Xi_b^{\prime0}B^-$ & $55.5^{+31.9}_{-18.9}$ & $11.9^{+6.9}_{-4.2}$ & $70.0^{+41.8}_{-23.1}$ \\
$\Omega_{bb}^{-}\to\Omega_b^-\bar B_s^0$ & $84.1^{+48.9}_{-27.5}$ & $17.1^{+10.5}_{-5.9}$ & $120^{+75}_{-45}$ \\
\hline
\multicolumn{4}{l}{$\mathcal B_{bc}\to\mathcal B_b\,D_{(s)}$} \\
$\Xi_{bc}^{+}\to\Lambda_b^0D^+$ & $-13.2^{+2.5}_{-3.5}$ & $-5.3^{+1.1}_{-1.6}$ & $-14.3^{+4.3}_{-6.7}$$^{\dagger}$ \\
$\Xi_{bc}^{+}\to\Xi_b^0D_s^+$ & $-15.0^{+3.7}_{-4.5}$ & $-5.6^{+1.5}_{-1.8}$ & $-15.1^{+5.6}_{-9.3}$$^{\dagger}$ \\
$\Omega_{bc}^{0}\to\Xi_b^0D^0$ & $15.9^{+4.3}_{-3.1}$ & $6.0^{+1.8}_{-1.3}$ & $14.5^{+8.9}_{-5.0}$$^{\dagger}$ \\
$\Xi_{bc}^{+}\to\Sigma_b^0D^+$ & $31.7^{+10.6}_{-9.1}$ & $7.0^{+2.4}_{-2.1}$ & $59.4^{+22.1}_{-17.2}$ \\
$\Xi_{bc}^{+}\to\Xi_b^{\prime0}D_s^+$ & $34.0^{+11.1}_{-8.6}$ & $7.3^{+2.6}_{-2.0}$ & $64.3^{+30.4}_{-21.1}$ \\
$\Omega_{bc}^{0}\to\Xi_b^{\prime0}D^0$ & $32.3^{+11.9}_{-9.1}$ & $6.9^{+2.7}_{-2.1}$ & $57.7^{+30.4}_{-17.5}$ \\
$\Omega_{bc}^{0}\to\Omega_b^-D_s^+$ & $52.4^{+16.8}_{-13.3}$ & $10.7^{+3.9}_{-3.0}$ & $96.1^{+51.5}_{-34.2}$ \\
\hline
\multicolumn{4}{l}{$\mathcal B_{bc}\to\mathcal B_c\,\bar B_{(s)}$} \\
$\Xi_{bc}^{+}\to\Lambda_c^+\bar B^0$ & $-9.0^{+2.1}_{-3.9}$ & $-9.0^{+3.2}_{-5.0}$ & $-3.0^{+1.8}_{-2.2}$$^{\dagger}$ \\
$\Xi_{bc}^{+}\to\Xi_c^+\bar B_s^0$ & $-9.4^{+2.4}_{-4.0}$ & $-8.6^{+3.1}_{-4.8}$ & $-2.9^{+2.0}_{-3.2}$$^{\dagger}$ \\
$\Omega_{bc}^{0}\to\Xi_c^+B^-$ & $11.0^{+4.0}_{-2.6}$ & $10.0^{+5.4}_{-3.6}$ & $3.3^{+2.8}_{-2.0}$$^{\dagger}$ \\
$\Xi_{bc}^{+}\to\Sigma_c^+\bar B^0$ & $15.5^{+6.5}_{-5.0}$ & $9.0^{+4.9}_{-3.4}$ & $24.9^{+6.1}_{-5.9}$ \\
$\Xi_{bc}^{+}\to\Xi_c^{\prime+}\bar B_s^0$ & $15.3^{+6.7}_{-4.4}$ & $8.7^{+4.8}_{-3.4}$ & $29.5^{+8.1}_{-8.4}$ \\
$\Omega_{bc}^{0}\to\Xi_c^{\prime+}B^-$ & $17.1^{+8.1}_{-5.1}$ & $9.6^{+5.8}_{-3.9}$ & $25.8^{+7.4}_{-6.4}$ \\
$\Omega_{bc}^{0}\to\Omega_c^0\bar B_s^0$ & $25.2^{+11.6}_{-7.0}$ & $13.6^{+8.8}_{-5.7}$ & $41.8^{+14.2}_{-11.6}$ \\
\end{tabular}}
\end{ruledtabular}
\end{table*}

With $\lambda_+>0$ for all baryons, the two methods give the same sign for every transition. The couplings of the other charge states
follow from isospin, e.g., $g(\Xi_{cc}^{++}\to\Sigma_c^{++}D^0)=\sqrt2\,g(\Xi_{cc}^{++}\to\Sigma_c^+D^+)$.

In method (a), removing the $\frac12^-$ doubly heavy baryon increases the antitriplet couplings by factors of $1.2$--$1.8$ relative
to the structure $\slashed q\gamma_5$ alone, whereas for the sextet the effect is below $10\%$. In method (b), $X_{++}$ is a small
difference of large terms for the antitriplet baryons and is therefore sensitive to the inaccuracies of the OPE, most of all for
$\mathcal B_{bc}\to\mathcal B_c\bar B_{(s)}$.

With the same residues of the singly heavy baryons, the two methods agree within a factor of $2.2$ for 25 of the 28 transitions. The
exceptions are the antitriplet transitions $\mathcal B_{bc}\to\mathcal B_c\bar B_{(s)}$, for which method (a) gives couplings larger by
factors of $3.0$--$3.3$. Three-particle meson LCDAs~\cite{Khodjamirian:2006st,Gubernari:2018wyi} and the factorizable four-particle
contributions, proportional to $\qbarq$, are not included in method (b); we estimate that the latter would increase its couplings by
factors of $1.4$--$2.7$ for the antitriplet and $1.2$--$1.5$ for the sextet baryons. We therefore consider method (a) as our main
result and regard the difference from method (b) as an indication of the systematic uncertainty.

With the HQET residues, the couplings of method (a) are smaller by factors of up to $4.9$ for the bottom and $1.9$ for the charmed
baryons. When the HQET residues are used in both methods, the agreement becomes much worse for the bottom baryons, which favors the residues
from our two-point sum rules.

Table~\ref{tab:comparison} compares our results with previous LCSR results. For the antitriplet, our couplings with the two-point residues agree within a
factor of two with those of Ref.~\cite{Hu:2025ajx} for $\Xi_{cc}^{++}\to\Lambda_c^+D^+$, $\Xi_{bc}^+\to\Lambda_c^+\bar B^0$, and
$\Xi_{bc}^+\to\Xi_c^+\bar B_s^0$, and are larger by factors of $2.3$--$10$ for the other transitions. With the HQET residues, the
$\mathcal B_{bc}\to\mathcal B_bD_{(s)}$ couplings agree with Ref.~\cite{Hu:2025ajx} within $15\%$. In that analysis the pseudoscalar
current enters with $f_Mm_M^2$ instead of Eq.~\eqref{eq:residues}, the $\frac12^-$ states are not removed, the functions $\psi_2$ and
$\psi_4$ enter as $\bar\Psi_2+\bar\Psi_4$ instead of $\bar\Psi_4-\bar\Psi_2$, and, for the $bb$ transitions, the Borel parameters
correspond to $\omega_0\approx1.6~\GeV$, far in the tail of the LCDAs. With the settings of Ref.~\cite{Hu:2025ajx}, our sum rule gives
$|g_{\Xi_{bb}^0\Lambda_b^0\bar B^0}|\approx4.3$--$5.1$ and $|g_{\Xi_{cc}^{++}\Lambda_c^+D^+}|\approx6.9$--$7.5$, compared with $2.76$
and $5.34$.

For the sextet baryons, our $\mathcal B_{cc}\to\mathcal B_cD_{(s)}$ couplings in Table~\ref{tab:results} are larger than the
LCSR results of Ref.~\cite{Xiaohui:2026owo} by factors of $2.5$--$3.0$ with the two-point residues and $1.3$--$1.7$ with the HQET
residues. The LCDA normalizations used in Ref.~\cite{Xiaohui:2026owo} correspond to residues close to our two-point values, and the pseudoscalar current is
normalized as in Eq.~\eqref{eq:residues}, so the difference is not caused by these inputs. It originates to a large extent from
the Borel parameters, $M_2^2=20$--$40~\GeV^2$ in Ref.~\cite{Xiaohui:2026owo}, which correspond to
$\omega_0\approx0.53$--$0.67~\GeV$. At $M_2^2=30~\GeV^2$ the pole contribution in our sum rule is only $20$--$25\%$, and our
couplings are smaller by factors of about $2$--$3$. With all the settings of Ref.~\cite{Xiaohui:2026owo}, including its inputs,
only the parallel LCDAs of the sextet baryons, stretched by a factor of two, and the structure $\slashed q\gamma_5$ alone, our sum
rule gives $11.5$, $12.9$, $11.7$, and $17.2$ for the four transitions, compared with $5.83$, $6.65$, $6.54$, and $11.60$ in
Ref.~\cite{Xiaohui:2026owo}. The remaining factor of $1.5$--$2.0$ may be related to the different duality region. The couplings of
Ref.~\cite{Xiaohui:2026owo} for $\Xi_{cc}^{++}\to\Sigma_c^{++}D^0$ and $\Xi_{cc}^{++}\to\Sigma_c^+D^+$ are nearly equal, whereas
isospin symmetry requires a ratio of $\sqrt2$.

Table~\ref{tab:comparison} also gives the couplings of method (a) in the SU(3) limit, obtained with $m_s=0$ and with all strange hadrons
replaced by their nonstrange partners. They satisfy the SU(3) relations
\begin{equation}
\begin{aligned}
g(\Xi_{QQ'}\to\Lambda_QM)&=g(\Xi_{QQ'}\to\Xi_QM_s)=-g(\Omega_{QQ'}\to\Xi_QM),\\
g(\Xi_{QQ'}\to\Sigma_QM)&=g(\Xi_{QQ'}\to\Xi_Q'M_s)=g(\Omega_{QQ'}\to\Xi_Q'M)=g(\Omega_{QQ'}\to\Omega_QM_s)/\sqrt2 .
\end{aligned}
\label{eq:su3}
\end{equation}
With the physical inputs, the ratios of our couplings to their SU(3)-limit values are $\SUthreeRangeA$ in method (a) ($\SUthreeRangeAH$
with the HQET residues) and $\SUthreeRangeB$ in method (b), i.e., SU(3) breaking is moderate. In contrast, the corresponding ratios of
Ref.~\cite{Hu:2025ajx}, taken relative to its nonstrange couplings, are $0.13$--$0.49$ for the charmed baryons in the final state and
$1.1$--$1.3$ for the bottom baryons.

\begin{table*}[!htbp]
\caption{Comparison of $|g|$ with the LCSR results of Refs.~\cite{Hu:2025ajx} and \cite{Xiaohui:2026owo}, whose
uncertainties are added in quadrature. The columns (a) and (b) are our results of Table~\ref{tab:results}. The SU(3) limit is method (a)
with the two-point residues and SU(3)-symmetric inputs.}
\label{tab:comparison}
\begin{ruledtabular}
{\small\setlength{\tabcolsep}{3pt}
\begin{tabular}{lcccccc}
 & \multicolumn{4}{c}{This work} & & \\
Transition & (a), two-point & SU(3) limit & (a), HQET & (b) & Ref.~\cite{Hu:2025ajx} & Ref.~\cite{Xiaohui:2026owo} \\
\hline
$\Xi_{cc}^{++}\to\Lambda_c^+D^+$ & $9.1^{+2.6}_{-1.7}$ & $9.1^{+2.6}_{-1.7}$ & $9.2^{+3.9}_{-3.3}$ & $6.6^{+2.1}_{-2.7}$ & $5.34\pm1.20$ & -- \\
$\Xi_{cc}^{++}\to\Xi_c^+D_s^+$ & $10.1^{+2.7}_{-2.1}$ & $9.1^{+2.6}_{-1.7}$ & $9.1^{+4.0}_{-3.2}$ & $6.6^{+3.5}_{-3.1}$ & $2.17\pm0.43$ & -- \\
$\Omega_{cc}^{+}\to\Xi_c^+D^0$ & $10.8^{+2.6}_{-1.8}$ & $9.1^{+2.6}_{-1.7}$ & $10.0^{+4.0}_{-3.3}$ & $7.0^{+2.7}_{-2.9}$ & $1.82\pm0.40$ & -- \\
$\Xi_{cc}^{++}\to\Sigma_c^+D^+$ & $17.3^{+5.1}_{-4.9}$ & $17.3^{+5.1}_{-4.9}$ & $9.9^{+4.2}_{-3.3}$ & $36.5^{+7.1}_{-9.0}$ & -- & $5.83^{+2.16}_{-2.41}$ \\
$\Xi_{cc}^{++}\to\Xi_c^{\prime+}D_s^+$ & $18.7^{+5.2}_{-4.7}$ & $17.3^{+5.1}_{-4.9}$ & $10.5^{+4.9}_{-3.7}$ & $41.7^{+10.6}_{-12.0}$ & -- & $6.65^{+2.25}_{-2.56}$ \\
$\Omega_{cc}^{+}\to\Xi_c^{\prime+}D^0$ & $18.6^{+5.6}_{-5.3}$ & $17.3^{+5.1}_{-4.9}$ & $10.4^{+4.8}_{-3.9}$ & $37.6^{+9.4}_{-9.2}$ & -- & $6.54^{+2.23}_{-2.51}$ \\
$\Omega_{cc}^{+}\to\Omega_c^0D_s^+$ & $29.5^{+8.4}_{-6.7}$ & $24.5^{+7.2}_{-7.0}$ & $15.5^{+7.9}_{-5.8}$ & $58.7^{+18.4}_{-16.5}$ & -- & $11.60^{+3.45}_{-4.02}$ \\
\hline
$\Xi_{bb}^{0}\to\Lambda_b^0\bar B^0$ & $26.1^{+10.3}_{-5.8}$ & $26.1^{+10.3}_{-5.8}$ & $10.6^{+4.2}_{-2.7}$ & $14.2^{+8.2}_{-6.0}$ & $2.76\pm1.92$ & -- \\
$\Xi_{bb}^{0}\to\Xi_b^0\bar B_s^0$ & $28.0^{+11.7}_{-7.5}$ & $26.1^{+10.3}_{-5.8}$ & $10.4^{+4.7}_{-2.9}$ & $15.0^{+11.3}_{-7.7}$ & $3.65\pm2.61$ & -- \\
$\Omega_{bb}^{-}\to\Xi_b^0B^-$ & $30.2^{+15.6}_{-8.8}$ & $26.1^{+10.3}_{-5.8}$ & $11.3^{+6.3}_{-3.4}$ & $14.4^{+11.6}_{-7.0}$ & $2.97\pm2.08$ & -- \\
$\Xi_{bc}^{+}\to\Lambda_b^0D^+$ & $13.2^{+3.5}_{-2.5}$ & $13.2^{+3.5}_{-2.5}$ & $5.3^{+1.6}_{-1.1}$ & $14.3^{+6.7}_{-4.3}$ & $5.39\pm1.02$ & -- \\
$\Xi_{bc}^{+}\to\Xi_b^0D_s^+$ & $15.0^{+4.5}_{-3.7}$ & $13.2^{+3.5}_{-2.5}$ & $5.6^{+1.8}_{-1.5}$ & $15.1^{+9.3}_{-5.6}$ & $6.62\pm1.18$ & -- \\
$\Omega_{bc}^{0}\to\Xi_b^0D^0$ & $15.9^{+4.3}_{-3.1}$ & $13.2^{+3.5}_{-2.5}$ & $6.0^{+1.8}_{-1.3}$ & $14.5^{+8.9}_{-5.0}$ & $7.02\pm1.31$ & -- \\
$\Xi_{bc}^{+}\to\Lambda_c^+\bar B^0$ & $9.0^{+3.9}_{-2.1}$ & $9.0^{+3.9}_{-2.1}$ & $9.0^{+5.0}_{-3.2}$ & $3.0^{+2.2}_{-1.8}$ & $10.80\pm3.63$ & -- \\
$\Xi_{bc}^{+}\to\Xi_c^+\bar B_s^0$ & $9.4^{+4.0}_{-2.4}$ & $9.0^{+3.9}_{-2.1}$ & $8.6^{+4.8}_{-3.1}$ & $2.9^{+3.2}_{-2.0}$ & $5.28\pm1.26$ & -- \\
$\Omega_{bc}^{0}\to\Xi_c^+B^-$ & $11.0^{+4.0}_{-2.6}$ & $9.0^{+3.9}_{-2.1}$ & $10.0^{+5.4}_{-3.6}$ & $3.3^{+2.8}_{-2.0}$ & $1.37\pm4.70$ & -- \\
\end{tabular}}
\end{ruledtabular}
\end{table*}

\section{Conclusion}
\label{sec:conclusion}

We have calculated the strong coupling constants of the $J^P=\frac12^+$ doubly heavy baryons with the antitriplet and sextet
singly heavy baryons and the pseudoscalar $D_{(s)}$ and $B_{(s)}$ mesons within light-cone QCD sum rules. Two sum rules have been
derived for each transition, with the distribution amplitudes of the singly heavy baryon, method (a), and of the heavy meson,
method (b). In both cases the contributions of the negative-parity baryons are removed.

With method (a), which is our main result, the magnitudes of the couplings are $\rangeATrip$ for the antitriplet and $\rangeASext$ for
the sextet baryons with the residues from our two-point sum rules, and $\rangeAHTrip$ and $\rangeAHSext$ with the residues from HQET
sum rules. This dependence on the residues is largest for the bottom baryons and is the main uncertainty of our results. The
comparison of the two methods favors the residues from our two-point sum rules. The SU(3) breaking in the couplings is at most about $20\%$.

The two methods give the same signs for all transitions. With the same residues, their magnitudes agree within a factor of about
two, except for the antitriplet transitions $\mathcal B_{bc}\to\mathcal B_c\bar B_{(s)}$, for which the result of method (b) is
unstable. For most transitions, our couplings are larger than those of previous light-cone sum-rule analyses.

The accuracy can be improved by including radiative corrections and the three- and four-particle contributions, and by more precise
residues of the bottom baryons. The couplings can be used in the analysis of weak decays in which doubly heavy baryons appear as
intermediate states.

\appendix

\section{Two-point sum rules}
\label{app:2pt}

The residues are obtained from the correlation functions
$\Pi(p)=i\int d^4x\,e^{ip\cdot x}\langle0|T\{\eta(x)\bar\eta(0)\}|0\rangle=\slashed p\,\Pi_1(p^2)+\Pi_2(p^2)$ of the currents in
Eqs.~\eqref{eq:curDH}--\eqref{eq:curS}. The negative-parity state is removed by the combination~\cite{Jido:1996ia}
\begin{equation}
\lambda_+^2e^{-m_+^2/M^2}=\frac{m_-\widehat\Pi_1(M^2)+\widehat\Pi_2(M^2)}{m_++m_-} .
\label{eq:2ptsr}
\end{equation}
The OPE includes the perturbative contribution and the condensates $\qbarq$, $m_q\qbarq$, $m_0^2\qbarq$, and, for the singly heavy
baryons, $\qbarq^2$ and $m_0^2\qbarq^2$. The thresholds are $\sqrt{s_0}=m_++(0.6\pm0.1)~\GeV$. In the Borel windows, the pole
contribution is above $50\%$ and the contribution of the highest-dimension condensate is below $15\%$. The results are given in
Table~\ref{tab:residues}.

The last column of Table~\ref{tab:residues} gives the residues of the singly heavy baryons from HQET sum rules. They are obtained with
$|f^{(1)}|=|f^{(2)}|=f/\sqrt2$ in Eq.~\eqref{eq:fnorm}, where $f_{\Lambda_b}=0.030\pm0.005$ and $f_{\Sigma_b}=0.038\pm0.005~\GeV^3$ are the
HQET values~\cite{Groote:1997yr,Ball:2008fw,Ali:2012pn} for the spinor normalization $\bar uu=1$. For $\Xi_b$, $\Xi_b'$, and $\Omega_b$ we
include the SU(3)-breaking factors $1.20\pm0.10$, $1.15\pm0.10$, and $1.30\pm0.15$, and for the $\Omega_b$ an additional factor of
$\sqrt2$ due to the identical light quarks. For the charmed baryons we use the same values as for the bottom baryons, with twice the
uncertainties.

\begin{table}[!htbp]
\caption{Borel windows and residues $\lambda_+$ (in $\GeV^3$) of the positive-parity baryons from the two-point sum rules. The last column gives
the residues of the singly heavy baryons from HQET sum rules.}
\label{tab:residues}
\begin{ruledtabular}
\begin{tabular}{lcclccc}
Baryon & $M^2$ ($\GeV^2$) & $\lambda_+$ & Baryon & $M^2$ ($\GeV^2$) & $\lambda_+$ & $\lambda_+$ (HQET) \\
\hline
$\Xi_{cc}$ & 2.25--3.50 & $0.098\pm0.004$ & $\Lambda_c$ & 1.50--2.00 & $0.026\pm0.002$ & $0.026\pm0.009$ \\
$\Omega_{cc}$ & 2.00--3.75 & $0.113\pm0.006$ & $\Xi_c$ & 1.50--2.25 & $0.034\pm0.002$ & $0.031\pm0.010$ \\
$\Xi_{bc}$ & 4.50--7.50 & $0.181\pm0.017$ & $\Sigma_c$ & 1.75--2.25 & $0.032\pm0.002$ & $0.019\pm0.005$ \\
$\Omega_{bc}$ & 4.00--7.50 & $0.198\pm0.026$ & $\Xi'_c$ & 1.75--2.50 & $0.038\pm0.002$ & $0.022\pm0.007$ \\
$\Xi_{bb}$ & 7.00--12.00 & $0.616\pm0.082$ & $\Omega_c$ & 1.75--2.75 & $0.045\pm0.002$ & $0.025\pm0.009$ \\
$\Omega_{bb}$ & 6.00--13.00 & $0.734\pm0.208$ & $\Lambda_b$ & 3.50--5.00 & $0.064\pm0.004$ & $0.026\pm0.004$ \\
 & & & $\Xi_b$ & 3.50--5.50 & $0.083\pm0.006$ & $0.031\pm0.005$ \\
 & & & $\Sigma_b$ & 4.00--5.50 & $0.086\pm0.004$ & $0.019\pm0.003$ \\
 & & & $\Xi'_b$ & 4.00--6.00 & $0.102\pm0.005$ & $0.022\pm0.004$ \\
 & & & $\Omega_b$ & 4.00--6.00 & $0.119\pm0.007$ & $0.025\pm0.005$ \\
\end{tabular}
\end{ruledtabular}
\end{table}

\section{Projectors of the heavy-baryon distribution amplitudes}
\label{app:proj}

For the antitriplet, the definitions~\eqref{eq:DA3} are equivalent to
\begin{equation}
\epsilon^{ijk}\langle0|q^i_{1\alpha}(t_1n)\,q^j_{2\beta}(t_2n)\,Q^k_\gamma(0)|\BQ(v)\rangle
=\big[Y\gamma_5C^{-1}\big]_{\beta\alpha}u_\gamma(v),
\label{eq:proj3}
\end{equation}
\begin{equation}
Y=\frac18f^{(1)}\psi_2\,\bar{\slashed n}+\frac14f^{(2)}\psi_{3\sigma}\,\frac i2\sigma_{\bar nn}+\frac14f^{(2)}\psi_{3s}
+\frac18f^{(1)}\psi_4\,\slashed n .
\label{eq:Y3}
\end{equation}
For the sextet, with the spin-$\frac12$ vector-spinor $R^\mu=(\gamma^\mu+v^\mu)\gamma_5u(v)/\sqrt3$,
\begin{equation}
\epsilon^{ijk}\langle0|q^i_{1\alpha}(t_1n)\,q^j_{2\beta}(t_2n)\,Q^k_\gamma(0)|\BQ(v)\rangle
=\frac1{4\sqrt3}\big[Y_\mu C^{-1}\big]_{\beta\alpha}R^\mu_\gamma(v),
\label{eq:proj6}
\end{equation}
where
\begin{align}
Y_\mu&=f^{(2)}\Big[\tfrac12\Big(\psi_\perp^{n}\,\bar{\slashed n}+\psi_\perp^{\bar n}\,\slashed n\Big)\gamma^\perp_\mu
-\bar v_\mu\Big(\psi_\parallel^{n\bar n}\,\tfrac i2\sigma_{n\bar n}+\psi_\parallel^{1}\Big)\Big]
\nonumber\\&\quad
+f^{(1)}\Big[\gamma^\perp_\mu\Big(\psi_\perp^{1}+\psi_\perp^{n\bar n}\,\tfrac i2\sigma_{\bar nn}\Big)
+\tfrac12\,\bar v_\mu\Big(\psi_\parallel^{n}\,\bar{\slashed n}-\psi_\parallel^{\bar n}\,\slashed n\Big)\Big],
\label{eq:Y6}
\end{align}
with $n\cdot\bar n=2$, $\bar v=(n-\bar n)/2$, and $\gamma^\perp_\mu=\gamma_\mu-\frac12(n_\mu\bar{\slashed n}+\bar n_\mu\slashed n)$
the part of $\gamma_\mu$ transverse to $n$ and $\bar n$. The eight terms correspond to the eight matrix elements defined in
Ref.~\cite{Ali:2012pn}. The relative signs of the parallel and transverse components that follow from these definitions are not
consistent with Lorentz covariance in the local limit, and we fix them by this requirement and by $f^{(2)}=f^{(1)}$. The twist-3
functions $\psi_\parallel^{n\bar n}$ and $\psi_\parallel^1$ are symmetric and antisymmetric under $u\leftrightarrow\bar u$,
respectively.

\section{Operator product expansion in method (b)}
\label{app:opeB}

At $\beta=-1$, the invariant functions $\Pi_i$ ($i=1,\dots,4$) of Eq.~\eqref{eq:corrB} have the form
\begin{equation}
\Pi_i^{\rm OPE}=\frac{i\kappa f_Mm_M}{16\pi^2}\int_0^\infty d\omega\int_{m_Q^2}^\infty ds\,(1-x)^2
\bigg\{\phi_+(\omega)\,\frac{h_i^{(1)}}{s-P^2}+\bar\phi(\omega)\bigg[\frac{h_i^{(2)}}{s-P^2}+\frac{h_i^{(3)}}{(s-P^2)^2}\bigg]\bigg\},
\label{eq:opeB}
\end{equation}
where $\bar\phi(\omega)=\int_0^\omega d\tau\,[\phi_+(\tau)-\phi_-(\tau)]$, $x=m_Q^2/s$, $P=p+\sigma q$, and $\sigma=\omega/m_M$. The constant $\kappa$ is equal to $N/\sqrt6$ for the antitriplet and to
$N/\sqrt2$ for the sextet baryons, with $N$ defined below Eq.~\eqref{eq:opeA}. It is multiplied by $-1$ for the transitions
$\Omega_{QQ'}\to\Xi_Q$ and by $\sqrt2$ for $\Omega_{QQ'}\to\Omega_Q$. For both types of baryons,
\begin{equation}
\begin{aligned}
h_1^{(1)}&=s-\sigma m_Qm_M, &
h_1^{(2)}&=-\frac{2(1+2x)\,p\cdot q+3m_Qm_M}{3m_M},\\
h_1^{(3)}&=\frac{2(s-m_Q^2)\,p\cdot q-3m_Qm_Ms+3\sigma m_M^2s}{3m_M},\qquad &
h_4^{(1)}&=-\frac{m_Q}{m_M},\\
h_4^{(2)}&=\frac{2(1+2x)}{3m_M}, &
h_4^{(3)}&=\frac{(1+2x)\,s}{3m_M} .
\end{aligned}
\label{eq:h14}
\end{equation}
For the antitriplet baryons, the remaining functions are
\begin{equation}
\begin{aligned}
h_2^{(1)}&=\frac{3m_Qm_M+4(1+2x)\,P\cdot q}{3m_M}, &
h_3^{(1)}&=\frac{3\sigma m_Qm_M-4s-2m_Q^2+4(1+2x)\,\sigma P\cdot q}{3m_M},\\
h_2^{(2)}&=2(1+2x), &
h_3^{(2)}&=\frac{2m_Q+2(1+2x)\,\sigma m_M}{m_M},\\
h_2^{(3)}&=\frac{2m_Q(m_Qm_M-P\cdot q)}{m_M},\qquad &
h_3^{(3)}&=\frac{m_Q(3s+2\sigma m_Qm_M-2\sigma P\cdot q)}{m_M},
\end{aligned}
\label{eq:h23L}
\end{equation}
and for the sextet baryons
\begin{equation}
\begin{aligned}
h_2^{(1)}&=m_Q, &
h_3^{(1)}&=\frac{2s+\sigma m_Qm_M}{m_M},\\
h_2^{(2)}&=0, &
h_3^{(2)}&=0,\\
h_2^{(3)}&=\frac{2(m_Ms+m_Q\,P\cdot q)}{m_M},\qquad &
h_3^{(3)}&=\frac{2\sigma m_Ms-m_Qs+2\sigma m_Q\,P\cdot q}{m_M} .
\end{aligned}
\label{eq:h23S}
\end{equation}

\bibliographystyle{utcaps_mod}
\bibliography{all}

\end{document}